\IfFileExists{pdfmanagement.sty}{%
  \RequirePackage{pdfmanagement}%
  \SetKeys[document/metadata]{lang=en-US,pdfversion=1.7,pdfstandard=A-2b}%
}{%
  \DocumentMetadata{lang=en-US,pdfversion=1.7,pdfstandard=A-2b}%
}
\documentclass[conference,letterpaper]{IEEEtran}
\usepackage[utf8]{inputenc}
\usepackage[T1]{fontenc}
\usepackage{url}
\usepackage[nocompress]{cite}
\usepackage[cmex10]{amsmath}
\usepackage{amssymb}
\usepackage{microtype}

\AddToDocumentProperties[hyperref]{pdftitle}{Linear Complexity of Periodic Arrays from Circular Costas Maps}
\AddToDocumentProperties[hyperref]{pdfauthor}{Francisco-Javier Soto, Lucía Cavada de la Riva}
\ExplSyntaxOn
\pdfmanagement_add:nnn {Info}{Title}{(Linear~Complexity~of~Periodic~Arrays~from~Circular~Costas~Maps)}

\pdf_string_from_unicode:nnN {utf16/hex}
  {Francisco-Javier~Soto,~Lucía~Cavada~de~la~Riva} \l_tmpa_str
\pdfmanagement_add:nne {Info}{Author}{\l_tmpa_str}
\ExplSyntaxOff
\newcommand{\bibdoi}[1]{\mbox{\url{#1}}}

\makeatletter

\def\@IEEEabskeysecsize{\normalsize}

\makeatother
\newtheorem{theorem}{Theorem}
\newtheorem{proposition}[theorem]{Proposition}
\newtheorem{corollary}[theorem]{Corollary}
\newcommand{\F}{\mathbb F}
\newcommand{\Z}{\mathbb Z}
\newcommand{\one}{\mathbf 1}
\newcommand{\LC}{L}
\newcommand{\LCn}{L_{\mathrm n}}
\DeclareMathOperator{\Val}{Val}
\DeclareMathOperator{\rank}{rank}
\DeclareMathOperator{\Hom}{Hom}
\DeclareMathOperator{\supp}{supp}
\begin{document}
\title{Linear Complexity of Periodic Arrays\protect\\ from Circular Costas Maps}
\author{%
\IEEEauthorblockN{\makebox[0.46\textwidth][c]{Francisco-Javier Soto}}
\IEEEauthorblockA{Departamento de Matemática Aplicada\\
y Ciencias de la Computación\\
Universidad de Cantabria, Santander, Spain\\
fjavier.soto@unican.es}
\and
\IEEEauthorblockN{\makebox[0.46\textwidth][c]{Luc\'ia Cavada de la Riva}}
\IEEEauthorblockA{Independent Researcher\\
Santander, Spain\\
lucia.cavada@outlook.es}
}
\maketitle
\thispagestyle{empty}

\begin{abstract}
Arce et al. conjectured that the normalized linear complexity of
an array of cyclic shifts of a column approaches that of the column
as the array grows. We show that the absolute difference can tend
to one even for coprime least periods. For primes $\ell\equiv3\pmod8$,
the binary Legendre sequence of period $\ell$ has normalized
complexity one. Along an infinite sequence of such primes, we
construct shifts of least period $\ell-1$ for which the normalized
complexity of the array tends to zero, whereas for Welch shifts it
tends to one.
We prove that circular Costas maps, including Welch maps,
maximize linear complexity among shifts of period $N-1$ for every
input indexed by an abelian group of order $N$, provided the
coefficient characteristic $p$ does not divide $N$. For the inverse
map, we determine the complexity for any constant filling of the
missing column. Under the same hypothesis, the normalized complexities
of the array and its input differ by at most $2/N$ in both constructions,
even when $p\mid N-1$. For $N=p^d$, we characterize the inputs attaining
the maximum linear complexity $\binom{p+1}{2}^{d}-1$ in each construction.
\end{abstract}

\section{Introduction}\label{sec:intro}
Periodic arrays with good correlation properties have been proposed
for communications and digital watermarking~\cite{MorenoTirkel2011,GomezPerezGomezTirkel2017}.
We are interested in their linear complexity, i.e., the least number
of initial values needed to determine the whole array from its linear
recurrences~\cite{GomezPerez2018}. For a sequence, this is the length
of a shortest linear feedback shift register generating it~\cite{Massey1969}.
Sakata~\cite{Sakata1978} studied recurrences for doubly periodic
arrays. For higher dimensions, see~\cite{GomezPerez2018,GomezPerez2015,Rubio2016}.

The \emph{composition method} places cyclic shifts of a sequence
side by side. All columns satisfy the same recurrences, but
recurrences involving several columns depend on the shifts. How much can the complexity of the
array vary for a given column and fixed periods?
For binary Legendre columns, Arce-Nazario et al.~\cite[Conj.~1]{ArceNazario2020}
conjectured that all shifts attain their upper bound.

To compare the array with a column, we divide each linear complexity
by the number of entries in one period. For logarithmic shifts,
G\'omez-P\'erez et al.~\cite[Conj.~2]{GomezPerez2015Max} conjectured
that the normalized complexities approach each other as the
characteristic of the index field grows. Arce et al.~\mbox{\cite[Conjs.~1 and~2]{Arce2024}}
conjectured exact formulas for five families and asymptotic
equality for arbitrary compositions.

Both maximality and asymptotic equality can fail for binary Legendre
columns. By interleaving two sequences of coprime periods, we obtain
shifts for which the normalized complexity of the array tends to
zero. Welch shifts, the successive powers of a primitive element,
give a limit of one for the same columns
and least periods (Proposition~\ref{prop:counter}).

For columns of odd prime period, the Fourier argument
in~\cite[Thms.~10 and~18]{SotoFFTA} proves maximality for Welch
shifts when the coefficient characteristic is coprime to both periods.
Since the shift period is even, this excludes binary columns.
We therefore transform only the columns and use the formula of
Massey and Serconek~\cite[Prop.~2]{MasseySerconek1996} in the other
direction.

At each nonzero lag, the differences of the Welch shifts run through
all nonzero field elements. In finite abelian groups this property
of circular Costas maps~\cite{TorresRubio2023} suffices for maximality
when the characteristic does not divide the group order. The inverse
of a Welch map gives logarithmic shifts, leaving one column
unspecified. We determine the complexity for any constant filling
and prove asymptotic equality in both constructions. For the
Sidelnikov arrays $A_3$ in~\cite[Fig.~4]{Arce2024}, replacing the zero
column by a column of ones increases the complexity by one.

When the characteristic divides the group order, we determine the
maximum over all inputs and show that, for fixed characteristic,
the normalized maximum tends to zero as the group order grows.

\section{Linear Complexity and Composition}\label{sec:prelim}
Let $\F_q$ have characteristic $p$. We write finite abelian groups
additively, with $\Z_n=\Z/n\Z$, and denote by $\one_E$ the indicator
of $E$ and by $\one$ the constant function $1$.

A \emph{periodic array} with period vector $(n_1,\ldots,n_d)$ is a function
$u\colon G\to\F_q$, where $G=\Z_{n_1}\times\cdots\times\Z_{n_d}$.
In $\mathcal P=\F_q[X_1,\ldots,X_d]$, let $X_i$ act on $u$ by a forward
shift in coordinate $i$~\cite[Sects.~2.1--2.2]{GomezPerez2018},~\cite{Rubio2016}.
The \emph{recurrence ideal} of $u$ is $\Val(u)=\{f\in\mathcal P : fu=0\}$.
Its \emph{linear complexity} is
$\LC(u)=\dim_{\F_q}(\mathcal P/\Val(u))$~\cite[Def.~3]{Arce2024}.

Identify $u$ with $U=\sum_g u(g)e_g$ in the group algebra
$\F_q[G]$, where $e_ge_h=e_{g+h}$. Multiplication $\mu_U$ by $U$
sends $e_h$ to $u(\cdot-h)$, so its image is the span of the
translates of $u$. By periodicity, the map $f\mapsto fu$ has the
same image, and its kernel is $\Val(u)$. Thus, as in~\cite[Prop.~3]{SotoFFTA},
\begin{equation}\label{eq:rank}
 \LC(u)=\rank_{\F_q}(\mu_U)
        =\rank_{\F_q}\bigl(u(g-h)\bigr)_{g,h\in G}.
\end{equation}
We use~\eqref{eq:rank} for any finite abelian group $G$. Translations,
group isomorphisms and scalar extensions preserve this rank.
The \emph{normalized linear complexity} is $\LCn(u)=\LC(u)/|G|$~\cite[Def.~4]{Arce2024},
with the specified periods even when they are not minimal.

\subsection{Partial Fourier transforms}
Let $H$ be a finite abelian group of order $N$ with $p\nmid N$,
and let $K/\F_q$ be a finite splitting field for $H$.
Write $\widehat H=\Hom(H,K^\times)$ and let $\chi_0$ be the trivial
character. For $s\colon H\to\F_q$ and $\chi\in\widehat H$, put
$\widehat s(\chi)=\sum_{h\in H}s(h)\chi(h)$.

By~\cite[Thm.~7]{SotoFFTA}, $\LC(s)=|\supp(\widehat s)|$, where
$\supp(\widehat s)=\{\chi : \widehat s(\chi)\ne0\}$. This also follows
by Fourier inversion from~\cite[Thms.~23 and~27]{SaintsHeegard1995}.

For $M\geq1$ and $u\colon\Z_M\times H\to\F_q$, we take the Fourier
transform of each column and form the polynomials
\begin{equation}\label{eq:component}
 U_\chi(X)=\sum_{i=0}^{M-1}\left(\sum_{h\in H}u(i,h)\chi(h)\right)X^i.
\end{equation}
Since $X^M-1$ may have repeated roots, we work in $R=K[X]/(X^M-1)$.
The character decomposition of $K[H]$~\cite[Prop.~5]{SotoFFTA} yields
$$
 K[\Z_M\times H]\cong\prod_{\chi\in\widehat H}R,\qquad
 e_{(i,h)}\longmapsto (X^i\chi(h))_\chi.
$$
Under this isomorphism $U$ maps to $(U_\chi)_\chi$, so
\begin{equation}\label{eq:partial-rank}
 \LC(u)=\sum_{\chi\in\widehat H}\rank_K(\mu_{U_\chi}).
\end{equation}
For $t\in R$, the circulant rank formula~\cite[Sect.~5]{Daykin1960} gives
\begin{equation}\label{eq:cyclic-rank}
 \rank_K(\mu_t)=M-\deg\gcd(t,X^M-1).
\end{equation}
The gcd counts multiplicities and is independent of the representative
of $t$. In particular, the rank is $M$ exactly for units of $R$.

Put $J_M(X)=1+X+\cdots+X^{M-1}$. Since $XJ_M=J_M$ in $R$, we have
\begin{equation}\label{eq:J}
 tJ_M=t(1)J_M,\qquad J_M^2=MJ_M.
\end{equation}
Multiplication by $J_M$ has rank one, even if $p\mid M$ and $J_M^2=0$.

\subsection{A composition formula}\label{sec:composition}
Given a column $s\colon H\to\F_q$ and shifts $\tau\colon\Z_M\to H$,
let $a(i,h)=s(h-\tau(i))$. Substituting $h=x+\tau(i)$
in~\eqref{eq:component}, we obtain $A_\chi=\widehat s(\chi)T_{\tau,\chi}$, where
$$
 T_{\tau,\chi}(X)=\sum_{i=0}^{M-1}\chi(\tau(i))X^i.
$$
For $p\nmid N$ and arbitrary $M$,~\eqref{eq:partial-rank}
and~\eqref{eq:cyclic-rank} give
\begin{equation}\label{eq:composition-rank}
 \LC(a)=\sum_{\chi\in\supp(\widehat s)}
 \bigl[M-\deg\gcd(T_{\tau,\chi},X^M-1)\bigr].
\end{equation}
If $p\nmid M$, each term counts the roots of $X^M-1$ in a splitting
field at which $T_{\tau,\chi}$ is nonzero. For cyclic $H$ we
recover~\cite[Thm.~10]{SotoFFTA}.

Put $\varepsilon(u)=1$ if $\sum_g u(g)\ne0$ in $\F_q$ and $0$
otherwise. In any characteristic we have
\begin{equation}\label{eq:bounds}
 \LC(s)\leq\LC(a)\leq M\bigl(\LC(s)-\varepsilon(s)\bigr)+\varepsilon(s).
\end{equation}
Indeed, if $V$ is the span of the translates of $s$, the translates of
$a$ span a subspace of $V^M$ projecting onto $V$ in each column.
All column sums agree in this subspace. When $\varepsilon(s)=1$,
summation maps $V$ onto $\F_q$, so these equalities impose $M-1$
independent conditions on $V^M$.

For $p\nmid N$, the trivial character contributes $\varepsilon(s)$
to~\eqref{eq:composition-rank} since $T_{\tau,\chi_0}=J_M$. Thus the
upper bound in~\eqref{eq:bounds} holds with equality if and only if
$T_{\tau,\chi}$ is a unit for every nontrivial $\chi\in\supp(\widehat s)$.
For cyclic $H$ and $p\nmid N$, the upper bound recovers
\cite[Thms.~1 and~2]{ArceNazario2020}, since $\varepsilon(s)=1$ exactly
when $X-1$ divides the minimal polynomial of $s$~\cite[Prop.~11]{SotoFFTA}.

\section{Circular Costas Constructions}\label{sec:costas}
Let $H$ be a finite abelian group of order $N\geq2$ and set $M=N-1$.
An injection $\tau\colon\Z_M\to H$ is a \emph{circular Costas map}~\cite[Def.~11]{TorresRubio2023}
if
\begin{equation}\label{eq:costas}
 \{\tau(i+k)-\tau(i) : i\in\Z_M\}=H\setminus\{0\},\quad k\ne0.
\end{equation}
We say that $\tau$ is \emph{standard} if its image is $H\setminus\{0\}$.
Translating the omitted value to zero simply translates the array.

For $H=(\F_N,+)$ and $g$ primitive in $\F_N$, the \emph{Welch map}
$\tau(i)=g^i$ is a standard circular Costas map since $g^i(g^k-1)$ runs
through $\F_N^\times$ for $k\ne0$. Low and Schmidt~\cite[Cor.~3(a)]{LowSchmidt2026}
proved that, up to translation and group isomorphisms, every circular
Costas map between finite abelian groups is of this form.
We use this classification only when $p\mid N$.

\subsection{The direct construction}
\begin{theorem}\label{thm:direct}
Let $\tau\colon\Z_{N-1}\to H$ be a circular Costas map and $p\nmid N$.
For every $s\colon H\to\F_q$, the array $a(i,h)=s(h-\tau(i))$
attains the upper bound in~\eqref{eq:bounds}, i.e.,
\begin{equation}\label{eq:direct}
 \LC(a)=(N-1)\bigl(\LC(s)-\varepsilon(s)\bigr)+\varepsilon(s).
\end{equation}
In particular, $\LCn(a)=\LCn(s)$ when $\sum_hs(h)=0$.
\end{theorem}
\begin{IEEEproof}
By the equality criterion for~\eqref{eq:bounds}, it suffices to invert
$T_{\tau,\chi}$ in $R$ for $\chi\ne\chi_0$. Modulo $X^M-1$, the
coefficient of $X^k$ in
$T_{\tau,\chi}(X)T_{\tau,\chi^{-1}}(X^{-1})$ is
$$
 \sum_{i\in\Z_M}\chi\bigl(\tau(i+k)-\tau(i)\bigr).
$$
For $k=0$ the sum is $M$, while for $k\ne0$ it is
$\sum_{h\ne0}\chi(h)=-1$ by~\eqref{eq:costas} and orthogonality. Therefore
\begin{equation}\label{eq:product}
 T_{\tau,\chi}(X)T_{\tau,\chi^{-1}}(X^{-1})=N-J_M(X).
\end{equation}
Since $M=N-1$,~\eqref{eq:J} gives $(N-J_M)(1+J_M)=N$.
As $p\nmid N$, we obtain
\begin{equation}\label{eq:inverse}
 T_{\tau,\chi}^{-1}
 =N^{-1}T_{\tau,\chi^{-1}}(X^{-1})(1+J_M),
\end{equation}
which holds even when $p\mid M$.
\end{IEEEproof}

For $N>2$, the graph of $\tau$ is a direct product difference
set~\cite[Thm.~23]{TorresRubio2023}, so~\eqref{eq:product} is the
$\chi$-component of Ganley's identity~\cite[eq.~(2.2)]{Ganley1977}
with parameters $(M,N,M,1)$.

\subsection{The transposed construction}
Transposing the graph of a standard map $\tau$ gives the graph of
$\tau^{-1}$, leaving the column at zero unspecified. The effect of
filling such a column can already be seen in the Moreno--Maric
example~\cite[Example~1]{Arce2024}, where a column of ones raises
the normalized complexity above that of the input.

For $c\colon\Z_M\to\F_q$ and $\lambda\in\F_q$, define on $H\times\Z_M$
\begin{equation}\label{eq:transposed-array}
 b_\lambda(h,j)=
 \begin{cases}
 c(j-\tau^{-1}(h)),&h\ne0,\\
 \lambda,&h=0.
 \end{cases}
\end{equation}
Write $P_c(X)=\sum_{j=0}^{M-1}c(j)X^j$ and let $\varepsilon_\lambda(c)$
be $1$ if $P_c(1)+\lambda\ne0$ and $0$ otherwise. In particular,
$\varepsilon_0(c)=\varepsilon(c)$.

\begin{theorem}\label{thm:transposed}
Let $p\nmid N$ and let $\tau$ be a standard circular Costas map.
For all $c$ and $\lambda$, the array in~\eqref{eq:transposed-array} satisfies
\begin{equation}\label{eq:transposed}
 \LC(b_\lambda)=(N-1)\LC(c-\lambda\one)+\varepsilon_\lambda(c).
\end{equation}
\end{theorem}
\begin{IEEEproof}
The column at $h=\tau(i)$ has polynomial $X^iP_c$ modulo $X^M-1$,
so taking the Fourier transform over $H$ gives
\begin{equation}\label{eq:transposed-component}
 B_{\lambda,\chi}=P_c T_{\tau,\chi}+\lambda J_M.
\end{equation}
Since $\tau$ is standard, $T_{\tau,\chi}(1)=\sum_{h\ne0}\chi(h)=-1$
for $\chi\ne\chi_0$. It follows from~\eqref{eq:J} that
$$
 B_{\lambda,\chi}=T_{\tau,\chi}(P_c-\lambda J_M).
$$
The first factor is a unit by~\eqref{eq:inverse}, so each of these
$N-1$ characters contributes $\LC(c-\lambda\one)$ by~\eqref{eq:rank}.

For the trivial character,~\eqref{eq:transposed-component} becomes
$$
 B_{\lambda,\chi_0}=\left(\sum_jc(j)+\lambda\right)J_M,
$$
which contributes $\varepsilon_\lambda(c)$, proving~\eqref{eq:transposed}.
\end{IEEEproof}

\subsection{Normalized complexity}\label{sec:normalized}
\begin{corollary}\label{cor:normalized}
Under the hypotheses of Theorems~\ref{thm:direct} and~\ref{thm:transposed},
respectively, we have
\begin{align*}
 \LCn(s)-\LCn(a)&=\frac{(M-1)\varepsilon(s)}{NM},\\
 \LCn(c)-\LCn(b_0)&=\frac{\LC(c)-\varepsilon(c)}{NM}.
\end{align*}
Both differences lie in $[0,(M-1)/(NM)]$.
Let $e$ be the multiplicity of $1$ in $X^M-1$. For each $\lambda\ne0$,
$$
 -\frac1M\leq\LCn(c)-\LCn(b_\lambda)\leq\frac{2M-e}{NM}.
$$
All endpoints are attained.
\end{corollary}
\begin{IEEEproof}
The identities follow on normalizing~\eqref{eq:direct}
and~\eqref{eq:transposed}. Since $\LC(c)=M$ implies $P_c(1)\ne0$
by~\eqref{eq:cyclic-rank}, we have $\LC(c)-\varepsilon(c)\leq M-1$.
The zero input and the indicator of zero attain the two endpoints
in each case.

For $\lambda\ne0$, put $\Delta=\LC(c)-\LC(c-\lambda\one)$. Since multiplication
by $\lambda J_M$ has rank one, $|\Delta|\leq1$. By~\eqref{eq:transposed},
$$
 NM\bigl(\LCn(c)-\LCn(b_\lambda)\bigr)
 =M\Delta+\LC(c)-\varepsilon_\lambda(c).
$$
The right-hand side is at least $-M-1$, with equality for $c=0$.
If $\Delta\leq0$, it is at most $M\leq 2M-e$.

If $\Delta=1$, subtracting $\lambda J_M$ from $P_c$ increases
the degree of the gcd in~\eqref{eq:cyclic-rank} by one. Since
$J_M=(X^M-1)/(X-1)$, only $X-1$ can gain multiplicity.
Its multiplicity in $J_M$ is $e-1$, so it must have multiplicity
$e-1$ in $P_c$ and at least $e$ in $P_c-\lambda J_M$.
Thus $\LC(c)\leq M-e+1$ and $P_c(1)=M\lambda$. In particular,
$P_c(1)+\lambda=N\lambda\ne0$, which gives the upper bound.
To attain it, take $P_c-\lambda J_M=(X-1)^e$ modulo $X^M-1$.
Then $P_c$ has multiplicity $e-1$ at $1$ and is nonzero at every
other root of $X^M-1$.
\end{IEEEproof}

In both constructions the normalized complexities differ by at most $2/N$.
For $H=(\F_N,+)$, taking $\tau(i)=g^{-i}$ gives the columns
$c(j+\log_g h)$ for $h\ne0$. Thus the asymptotic equality
conjectured in~\cite[Sect.~2.1 and Conj.~2]{GomezPerez2015Max} holds
for these logarithmic shifts whenever $p\nmid N$, irrespective
of the constant filling.

\subsection{When the characteristic divides $N$}
If $p\mid N$, the existence of $\tau$ implies $N=p^d$~\cite[Cor.~26]{TorresRubio2023}.
By~\cite[Cor.~3(a)]{LowSchmidt2026} and the invariance of~\eqref{eq:rank},
we may assume that $\tau$ is a Welch map.

\begin{proposition}\label{prop:matching}
Let $N=p^d$, $H=(\F_N,+)$ and $\tau(i)=g^i$ with $g$ primitive in $\F_N$.
For each $\lambda\in\F_q$,
$$
 \max_s\LC(a)=\max_c\LC(b_\lambda)=\binom{p+1}{2}^{d}-1.
$$
The direct array attains the maximum if and only if $\LC(s)=N$.
The transposed array attains it if and only if $\LC(c-\lambda\one)=M$.
\end{proposition}
\begin{IEEEproof}
Since $p\nmid M$, we can argue as in~\eqref{eq:partial-rank},
now transforming along $\Z_M$ over a field containing $\F_q$ and $\F_N$.
Write the characters as $i\mapsto g^{ki}$ for $1\leq k\leq M$,
using $k=M$ for the trivial character so that $f_k(x)=x^k$
vanishes at zero in every case.

Put $P=P_c-\lambda J_M$. For each $k$, we have
$$
 \begin{aligned}
 \sum_i g^{ki}a(i,x)&=\sum_{y\in H}s(y)(x-y)^k,\\
 \sum_j g^{kj}b_\lambda(x,j)&=P(g^k)x^k+\lambda J_M(g^k).
 \end{aligned}
$$
The first identity follows on setting $y=x-g^i$, since the term
at $y=x$ vanishes. For the second, subtract $\lambda$ from every
entry. The column at zero then vanishes, and for $x\ne0$ the shift
of $c-\lambda\one$ by $\log_g x$ gives the factor $x^k$. Adding back
the constant contributes $\lambda J_M(g^k)$.

Since $J_M(g^k)=\sum_{y\in H}(x-y)^k$, both components are linear
combinations of translates of $f_k$ and hence contribute at most
$\LC(f_k)$ each. The sums of the coefficients are $\sum_y s(y)$
and $P(g^k)+N\lambda=P(g^k)$, respectively.

To determine when equality holds, let $V$ be the span of the
translates of a nonzero function $f$ on $H$. If $T$ is a linear
combination of translations with coefficient sum $t$, the translates
of $Tf$ span $T(V)\subseteq V$. The translations commute and their
$p$th powers are the identity, so $T^p=t^p I$. Thus $T$ is invertible
on $V$ if $t\ne0$ and nilpotent otherwise. Since $V\ne0$, we have
$T(V)=V$ precisely when $t\ne0$.

For $a$ we have equality for every $k$ precisely when $\sum_y s(y)\ne0$.
Applying this argument to $s=\sum_y s(y)\one_{\{0\}}(\cdot-y)$
shows that this is equivalent to $\LC(s)=N$.
For $b_\lambda$ we need $P(g^k)\ne0$ for all $k$,
i.e., $\LC(c-\lambda\one)=M$
by~\eqref{eq:cyclic-rank}. Both conditions hold if $s$ and
$c-\lambda\one$ are indicators of zero.

To compute $\LC(f_k)$, write $k=\sum_{j=0}^{d-1}k_jp^j$ in base $p$.
The evaluation lemma in~\cite[Sect.~4.1]{Brouwer1992} and Lucas's theorem give
$$
 \LC(f_k)=\rank\bigl((x-h)^k\bigr)_{x,h\in\F_N}=\prod_j(k_j+1).
$$
Indeed, since $k<N$, evaluation preserves the rank of the
antidiagonal coefficient matrix of $(X-Y)^k$. Now
$\binom{k}{i}$ is nonzero modulo $p$ exactly when the base-$p$ digits
of $i$ satisfy $i_j\leq k_j$ for all $j$.
Summing over all nonzero digit tuples yields $(1+\cdots+p)^d-1$.
\end{IEEEproof}

For $s=\one_{\{0\}}$ we obtain the indicator of the graph of $\tau$.
The upper bound for general $s$ also follows by writing $a$ as a
sum of translates of this indicator weighted by $s$
(cf.~\cite[Sect.~6 and Thm.~7.1]{GomezPerezGomezTirkel2017}).
For $p=2$ and $d\geq2$, Zhang et al.~\cite[Thm.~6]{Zhang2010}
obtained $3^d-1$ for the indicator. Reversing both cyclic
indices in~\eqref{eq:rank}, we recover the entries
$\one_{\{g^{j-i}\}}(x-h)$ of~\cite[eqs.~(12)--(13)]{Zhang2010}.

For fixed $p$, the normalized maximum tends to zero as $d$ grows,
although $\LCn(\one_{\{0\}})=1$. Letting $p$ grow gives a
counterexample to~\cite[Conj.~2]{GomezPerez2015Max} if the two
characteristics may coincide. Take $d=1$, $\tau(i)=g^{-i}$,
$c=\one_{\{0\}}$, and $\lambda=0$. Then $\LCn(c)=1$ and
$\LCn(b_0)=(p+2)/(2p)\to1/2$.

\section{Applications}\label{sec:applications}
\subsection{Binary Legendre arrays}
For an odd prime $\ell$, let $s\colon\F_\ell\to\F_2$ be the
\emph{binary Legendre sequence}, the indicator of the nonzero squares.
For $\tau\colon\Z_{\ell-1}\to\F_\ell$, put $a(i,x)=s(x-\tau(i))$.
Since $s$ has least period $\ell$, distinct shifts give distinct columns.
Table~\ref{tab:legendre} follows from~\eqref{eq:direct}, the values of
$\LC(s)$ in Ding et al.~\cite[Thm.~1]{DingHellesethShan1998}, and the
parity of the weight $(\ell-1)/2$.

\begin{table}[!ht]
\caption{Legendre arrays with circular Costas shifts}\label{tab:legendre}
\centering
\begin{tabular}{cccc}
\hline
$\ell\bmod 8$ & $\LC(s)$ & $\varepsilon(s)$ & $\LC(a)$\\
\hline
$1$ & $(\ell-1)/2$ & $0$ & $(\ell-1)^2/2$\\
$3$ & $\ell$       & $1$ & $(\ell-1)^2+1$\\
$5$ & $\ell-1$     & $0$ & $(\ell-1)^2$\\
$7$ & $(\ell+1)/2$ & $1$ & $(\ell-1)^2/2+1$\\
\hline
\end{tabular}
\end{table}

Over $\F_\ell$, every circular Costas map is a Welch exponential
up to translation and scaling~\cite[Prop.~9]{TorresRubio2023},~\cite[Thm.~3.4]{MuratovicRibic2015}.
The arrays in Table~\ref{tab:legendre} attain the bounds in~\cite[Prop.~6]{ArceNazario2020}
for shift period $\ell-1$. This proves the Welch case conjectured by
Qui\~nones et al.~\cite[slide~19, case~2.1]{Quinones2019}.
They also report that linear shifts can fall short when $\ell$ divides
the shift period~\cite[slide~18]{Quinones2019}.
Rubio~\cite[slide~54]{Rubio2021} conjectured
that period $\ell-1$ alone suffices.

\subsection{How far can other shifts fall short?}\label{sec:other}
For $\ell=7$, take $S=(0,2,2,6,1,3)$ from~\cite[Example~1]{SotoGomezGomezPerez2024}.
Each $\tau=uS$, $u\in\F_7^\times$, has least period six since zero
occurs once. Still, only three arrays attain the bound.

Over $\F_8$, fix one of the three nontrivial characters
$\chi\in\supp(\widehat s)$. Doubling permutes the squares modulo $7$,
so $\widehat s(\chi)^2=\widehat s(\chi)=1$. The sum of $\chi$ over
the nonsquares is then $-1-1=0$. Thus for $w=\chi(u)$,
$w+w^2+w^4$ is $1$ if $u$ is a square and $0$ otherwise.

The polynomial $T=T_{\tau,\chi}$ in~\eqref{eq:composition-rank} is
$$
 T(X)=1+w^2X+w^2X^2+w^6X^3+wX^4+w^3X^5.
$$
As $X^6-1=(X+1)^2(X^2+X+1)^2$, we first compute
$$
 \begin{aligned}
 T(1)&=(1+w^2)(1+w+w^2+w^4),\\
 T'(1)&=T(1)+1+w+w^2.
 \end{aligned}
$$
Since $w$ has order seven, $T(1)=0$ exactly when $u$ is a square,
in which case $T'(1)\ne0$. Modulo $X^2+X+1$, which is irreducible
over $\F_8$, the coefficient of $X$ in $T$ is $w+w^3\ne0$.
Thus~\eqref{eq:composition-rank} gives $\LC(a)=1+3\cdot5=16$ for $u=1,2,4$
and $\LC(a)=1+3\cdot6=19$ for $u=3,5,6$.

With shifts $uS$ in the first line of~\cite[eq.~(1)]{SotoGomezGomezPerez2024},
recoding $+1,-1$ as $0,1$ gives the column $s(-x)$ since $-1$ is a
nonsquare modulo $7$. The $n$th term is $s(-n-\tau(n))=a(n,-n)$.
The map $n\mapsto(n\bmod 6,-n\bmod 7)$ identifies $\Z_{42}$
with $\Z_6\times\F_7$, so the recoded sequence has complexity $\LC(a)$.

Taking $t_i=g^{\tau(i)}$ with $g$ primitive in $\F_8$ realizes
these shifts in~\cite[eq.~(3)]{ArceNazario2020}. Since scalar extension
preserves rank, $u=1$ refutes~\cite[Conjs.~1 and~2]{ArceNazario2020}.
With Rubio's column $s(-x)$~\cite[slides~13--14]{Rubio2021} and shifts
$-S$, we obtain $a(i,-x)$ for $u=1$, refuting her conjecture.

Even with coprime least periods, the difference $\LCn(s)-\LCn(a)$
can tend to one, contrary to~\cite[Conj.~2]{Arce2024}
and its earlier formulation in~\cite[slide~57]{Rubio2021}.

\begin{proposition}\label{prop:counter}
Along an infinite sequence of primes $\ell\equiv3\pmod8$, the binary
Legendre column satisfies $\LCn(s)=1$ and there are shifts of least
period $\ell-1$ for which $\LCn(a)\to0$. For Welch shifts
$\LCn(a)\to1$ along the same primes.
\end{proposition}
\begin{IEEEproof}
Suppose $\ell\equiv3\pmod8$ and $\ell-1=2rt$ with $1<r<t$ and
$\gcd(r,t)=1$. Interleave two sequences of least periods $r$ and $t$
by setting
$$
 \tau(2j)=\one_{r\Z}(j),\qquad
 \tau(2j+1)=\one_{t\Z}(j).
$$
An odd period would make the two subsequences translates of one
another, so the least period of $\tau$ is $2\operatorname{lcm}(r,t)=2rt$.
Since $s\ne s(\cdot-1)$, the least coordinate periods of $a$ are
$2rt$ and $\ell$.

Split $a$ into its even and odd columns, setting the others to
zero in each part. The parts have periods $(2r,\ell)$ and $(2t,\ell)$,
so by~\eqref{eq:rank} and subadditivity of rank,
$\LC(a)\leq2r\ell+2t\ell$. Thus $\LCn(a)\leq1/r+1/t<2/r$.

Let $r\equiv1\pmod4$ tend to infinity. Since $\gcd(2r+1,8r^2)=1$,
Dirichlet's theorem gives a prime $\ell\equiv2r+1\pmod{8r^2}$
with $t=(\ell-1)/(2r)>r$. Then $t\equiv1\pmod{4r}$, so $\gcd(r,t)=1$
and $\ell\equiv3\pmod8$. The claims for $s$ and the Welch shifts
follow from Table~\ref{tab:legendre}.
\end{IEEEproof}

\subsection{Legendre floors and Sidelnikov columns}\label{sec:legendre-floors}
For an odd prime $\ell$, let $Q=\ell^2$ and let $\alpha$ generate
$\F_Q^\times$. Fix a basis to identify $(\F_Q,+)$ with $\Z_\ell^2$.

Following~\cite[Sect.~3.1]{Arce2024}, we use two-dimensional Legendre
arrays as \emph{floors}. Let $D'$ be the set of nonsquares in
$\F_Q^\times$ and $\eta$ the quadratic character, with $\eta(0)=0$.
The binary floor is $F_1=\one_{D'}$ and the ternary floor is
$F_2=\eta\bmod3$.

Multiplying both indices by a nonsquare turns the Paley adjacency
matrix into the translate matrix of $F_1$. Since $(Q-1)/4$ is even,
$\LC(F_1)=(Q-1)/2$ by~\cite[Sect.~4(iii)]{Brouwer1992}.
Equivalently, this is the dimension of the ideal generated by
$\one_{D'}$~\cite[Lemmas~3.7 and~3.11]{Garcia2026}.

For $B=(F_2(x-y))_{x,y\in\F_Q}$, the autocorrelation
identity~\cite[eq.~(2)]{GomezPerezGomezTirkel2017} gives
$BB^\top=QI-J$ over $\F_3$, with $J$ the all-one matrix.
For $\ell>3$, this product has rank $Q-1$ and $B\one=0$,
so $\LC(F_2)=Q-1$.

The binary \emph{Sidelnikov sequence} $C$ of period $Q-1$ is given by
$C(j)=\one_{D'}(\alpha^j+1)$~\cite[Sect.~3.2.2]{Arce2024}.
Taking $c=C$ and $\tau(i)=\alpha^i$ in~\eqref{eq:transposed-array},
write $A_{3,\lambda}=b_\lambda$ and $A_3=A_{3,0}$. The column at
$x\ne0$ is $C(j-\log_\alpha x)$. Shifting the floors by powers of
$\alpha$ as in~\cite[Sect.~III]{GomezPerez2015}, we obtain
$$
 A_4(i,x)=F_1(x-\alpha^i),\qquad
 A_5(i,x)=F_2(x-\alpha^i).
$$
Up to the choice of basis and the order of the coordinates, these
are the arrays in~\cite[Sect.~3]{Arce2024}. We prove the formulas
in~\cite[Conj.~1 and Table~1]{Arce2024} for $F_1,A_4$ and, for $\ell>3$, also
for $F_2,A_5$. For $A_3$ the formula holds with the zero column
in~\cite[Fig.~4]{Arce2024} and fails with a column of ones.

\begin{corollary}\label{cor:applications}
For every odd prime $\ell$ and $Q=\ell^2$, we have
\begin{align}
 \LCn(A_3)&=\left(1-\frac1Q\right)\LCn(C),\label{eq:A3n}\\
 \LC(A_{3,1})&=\LC(A_3)+1,\label{eq:fill}\\
 \LCn(A_4)&=\LCn(F_1)=\frac{Q-1}{2Q}.\label{eq:A4n}
\end{align}
For $\ell>3$, we have
\begin{equation}\label{eq:A5n}
 \LCn(A_5)=\LCn(F_2)=1-\frac1Q.
\end{equation}
For $\ell=3$, $\LCn(F_2)=4/9$ and $\LCn(A_5)=1/8$.
\end{corollary}
\begin{IEEEproof}
Since $\alpha^j+1$ runs through $\F_Q\setminus\{1\}$, both $C$ and
$F_1$ have weight $(Q-1)/2$, which is even as $Q\equiv1\pmod8$. Theorem~\ref{thm:transposed}
gives~\eqref{eq:A3n} and reduces~\eqref{eq:fill} to
$\LC(C+\one)=\LC(C)$. In fact, $C$ and $C+\one$ have the same
recurrence ideal for every odd prime power $Q$.

Let $u$ be either sequence and $f(X)u=0$. Since
$f(X)(u+\one)=f(1)\one$, it suffices to show that $f(1)=0$.
If $Q\equiv3\pmod4$, then $u$ has odd weight, so this follows by
summing $f(X)u=0$ over a period.

Suppose $Q\equiv1\pmod4$. Since $1+\alpha^{-j}=\alpha^{-j}(1+\alpha^j)$
and $\alpha^{-j}$ is a nonsquare exactly when $j$ is odd, the reversal
$u^*(j)=u(-j)$ satisfies
$$
 u(j)+u^*(j)=C(j)+C(-j)=j\bmod 2.
$$
This holds also at $\alpha^j=-1$ since $(Q-1)/2$ is even.

Since $f(X^{-1})$ annihilates $u^*$, the product $f(X)f(X^{-1})$
annihilates the alternating sequence and its shift by one, and
therefore their sum $\one$. Thus $f(1)^2=0$. For $Q=\ell^2$,
\eqref{eq:fill} now follows from $\varepsilon_1(C)-\varepsilon_0(C)=1$.

Both floors have sum zero, so Theorem~\ref{thm:direct} gives
\eqref{eq:A4n} and, for $\ell>3$,~\eqref{eq:A5n}.

For $\ell=3$, the entries of $A_5$ lie in $\F_3$ and $3\mid Q$,
so we transform along $\Z_8$. Over $\F_9$, $F_2(x)=x^4$ is
the norm to $\F_3$ and
$$
 A_5(i,x)=(x-\alpha^i)^4=x^4-x^3\alpha^i-x\alpha^{3i}+\alpha^{4i}.
$$
The four characters of $\Z_8$ in this expansion are distinct.
By the digit count in the proof of Proposition~\ref{prop:matching},
the translate spans of $x^4,x^3,x,1$
have dimensions $4,2,2,1$, respectively, since $4=(11)_3$ and
$3=(10)_3$. Thus $\LC(F_2)=4$, as in~\cite[Sect.~4.1]{Brouwer1992},
and $\LC(A_5)=4+2+2+1=9$.
\end{IEEEproof}

\subsection{Least periods and an example}
A nonzero period of $F_1$ would partition $D'$ into orbits of size
$\ell$, yet $\ell\nmid |D'|$. A period of $F_2$ must fix its unique
zero. Thus distinct shifts give distinct floors and $A_4,A_5$ have
least coordinate periods $(Q-1,\ell,\ell)$.
The sign sequence in~\cite[Thm.~1]{LempelCohnEastman1977} is $2C-1$
with $C$ viewed over $\Z$. Since $Q\equiv1\pmod4$, its out-of-phase
autocorrelations lie in $\{0,-4\}$, so $C$ has least period $Q-1$.
As only the column at zero is constant, $A_{3,\lambda}$ has least
coordinate periods $(\ell,\ell,Q-1)$.

In $\F_9$ take the basis $1,\beta$ with $\beta^2=-1$. The element
$\alpha=1+\beta$ has order eight since $\alpha^4=-1$. We obtain
$C=(0,1,1,1,0,0,1,0)$, whereas $-\alpha=\alpha^5$ gives the
sequence $(C(5j))_j$ in~\cite[Sect.~3.2.2]{Arce2024}. For our choice,
$$
 P_C(X)=X+X^2+X^3+X^6=X(X+1)^2(X^3+X+1).
$$
Both $P_C$ and $P_{C+\one}=P_C+(X+1)^7$ have a double root
at $1$. As $X^8-1=(X+1)^8$, we obtain $\LC(C)=\LC(C+\one)=6$
from~\eqref{eq:cyclic-rank}. The increase from $48$ to $49$ in
Table~\ref{tab:F9} therefore comes from the trivial character
in~\eqref{eq:transposed-component}.

\begin{table}[!ht]
\caption{Complexities for $Q=9$}\label{tab:F9}
\centering
\begin{tabular}{lccc}
\hline
Input or array & Period vector & $\LC$ & $\LCn$\\
\hline
$C,\ C+\one$ & $(8)$ & $6$ & $3/4$\\
$A_{3,0}$ & $(3,3,8)$ & $48$ & $2/3$\\
$A_{3,1}$ & $(3,3,8)$ & $49$ & $49/72$\\
$F_1,\ F_2$ & $(3,3)$ & $4$ & $4/9$\\
$A_4$ & $(8,3,3)$ & $32$ & $4/9$\\
$A_5$ & $(8,3,3)$ & $9$ & $1/8$\\
\hline
\end{tabular}
\end{table}

\section*{Acknowledgment}
The first author was partially supported by the project Boolean Functions Meet Combinatorics
(BONITO, PCI2024-155063-2), funded by MICIU/\allowbreak AEI/\allowbreak10.13039/\allowbreak501100011033.

Most of this work was developed and written without the use of generative AI. The authors used ChatGPT to edit the text and find typos throughout the paper. ChatGPT also helped analyze the exceptional case $\ell=3$ in
Section~\ref{sec:legendre-floors}.

\clearpage
\begingroup
\linepenalty=10
\hyphenation{Trans}

\endgroup
\end{document}